\PassOptionsToClass{balance=false}{acmart}
\documentclass[sigplan,10pt,nonacm]{acmart}
\usepackage{colortbl}
\ifdefined\XeTeXversion
  \newcommand{\resultink}[1]{#1}
\else
  \usepackage{pdfrender}
  \newcommand{\resultink}[1]{\textpdfrender{TextRenderingMode=FillStroke,LineWidth=0.19pt,StrokeColor=black}{#1}}
\fi
\definecolor{tableHeader}{HTML}{D6D6D6}
\definecolor{tableSubhead}{HTML}{E7E7E7}
\definecolor{tableModerate}{HTML}{F1F1F1}
\definecolor{tableInk}{HTML}{141414}
\newcommand{\thlabel}[1]{\textcolor{tableInk}{\textbf{#1}}}
\newcommand{\resulttable}{%
  \renewcommand{\arraystretch}{1.16}%
  \setlength{\aboverulesep}{0pt}%
  \setlength{\belowrulesep}{0pt}%
}
\renewcommand\footnotetextcopyrightpermission[1]{}
\setcitestyle{numbers,sort&compress}
\microtypesetup{protrusion=false}

\hypersetup{keeppdfinfo=true}
\newcommand{\lead}[1]{\par\addvspace{\smallskipamount}\noindent\textbf{#1.}\enspace}

\title[When Does Waiting Save Energy in Interactive LLM Serving?]{When Does Waiting Save Energy\texorpdfstring{\\}{ }in Interactive LLM Serving?}
\author{Hanbo Ma}
\author{Zhongguo Li}
\author{Zezhi Tang}
\author{Zhengtao Ding}
\makeatletter
\renewcommand{\addresses}{\@author{\let\and\qquad\authors}}
\makeatother

\begin{document}
\pagestyle{plain}
\raggedbottom
\ifdefined\XeTeXversion
  \setlength{\textfloatsep}{9pt plus 2pt minus 2pt}
  \setlength{\dbltextfloatsep}{9pt plus 2pt minus 2pt}
  \setlength{\floatsep}{8pt plus 2pt minus 2pt}
  \setlength{\abovedisplayskip}{6pt plus 1pt minus 1pt}
  \setlength{\belowdisplayskip}{6pt plus 1pt minus 1pt}
\fi
\begin{abstract}
An LLM gateway can protect ongoing replies from a long prompt by sending it to an idle GPU. But doing so on every rejection can spread light traffic across the pool. When does it pay to wait? Observable Slack Reservation (OSR) uses token receipt times to estimate how much delay each stream can absorb and dispatch order to check prompts still awaiting a first token. If no busy replica qualifies, OSR can wait briefly and check again before using an idle GPU. We varied admission and waiting independently. On six Qwen windows at load 0.5 on four A800s, replacing a concurrency cap of 16 with resident checks cost 40.45\,Wh more per replay with immediate idle dispatch but saved 42.14\,Wh with waiting. This reversal held in all 18 four-arm blocks spanning two caps, nine trace starts and loads of 0.3 and 0.5. With equal waiting allowances on the Conversation trace at load 0.5, OSR saved 6.46\% on Qwen and 7.36\% on Llama over the cap of 16 on four A800s. On eight A800s with twice the target work, within-pool savings were 10.88\% and 7.77\%. In all 21 pairs, a larger fraction of each class met both latency targets. Against a phase-count rule at load 0.5, OSR saved energy in 15 of 18 pairs but increased interactive p99 time to first token in all 18, by 72\,ms on average. At load 0.7 on four GPUs, Llama used 0.45\% more energy under OSR than under the cap of 16.

\end{abstract}
\maketitle
\ifdefined\XeTeXversion
  \spaceskip=.25em plus .14em minus .12em\relax
\fi
\hypersetup{pdfpublisher={Authors},pdftitle={When Does Waiting Save Energy in Interactive LLM Serving?},pdfauthor={Hanbo Ma, Zhongguo Li, Zezhi Tang, Zhengtao Ding}}

\section{Introduction}
Why leave a GPU idle while a user waits for the first token? Consider a long prompt arriving while another user is reading a streamed reply. An idle GPU can start at once. A busy GPU could generate both replies together, but processing the new prompt (prefill) can delay the next token of the ongoing reply~\cite{distserve,sarathi}. Services provisioned for peaks face this choice even in quiet periods. In a production Conversation trace, peak token demand was 3.3 times the weekly minimum~\cite{dynamollm}.

We built \emph{Observable Slack Reservation} (OSR) around two decisions. Which busy replicas can absorb a prompt now? If none can, should the gateway use an idle GPU immediately? Waiting gives an ongoing reply a chance to advance or finish, at the expense of time left to deliver the new user's first token.

\begin{table}[!t]
\caption{Admission and idle dispatch. Top rows give mean Wh over six four-GPU Qwen windows at load 0.5. Differences use unrounded values. Below, both policies can wait. A win requires less energy and higher joint attainment in both classes than CAP16. We average paired energy changes (\%) and joint-rate changes (percentage points). Gray rows compare policies within each pool at Conversation load 0.5, targeting 3,600 or 7,200 GPU-s over 1,800\,s.}
\label{tab:headline}
\centering
\resulttable
\setlength{\tabcolsep}{4pt}
\begin{tabular}{@{}lrrr@{}}
\toprule
\rowcolor{tableHeader}
\thlabel{Idle rule} & \thlabel{CAP16 (Wh)} & \thlabel{OSR (Wh)} & \thlabel{OSR$-$CAP16}\\
\midrule
Immediate & 675.33 & 715.77 & $+40.45$\\
\rowcolor{tableModerate}
Wait      & 625.76 & 583.63 & \resultink{$\mathbf{-42.14}$}\\
\bottomrule
\end{tabular}\par\medskip
\setlength{\tabcolsep}{1.8pt}
\begin{tabular}{@{}lccrrrr@{}}
\toprule
\rowcolor{tableHeader}
\thlabel{Model} & \thlabel{GPUs} & \thlabel{Load} & \thlabel{Wins} & \thlabel{Energy} & \thlabel{Joint I} & \thlabel{Joint S}\\
\midrule
\rowcolor{tableModerate}
Qwen  & 4 & 0.5 & \resultink{\textbf{9/9}} & $-6.46\%$  & $+5.24$ & $+3.36$\\
\rowcolor{tableModerate}
      & 8 & 0.5 & \resultink{\textbf{3/3}} & $-10.88\%$ & $+5.00$ & $+2.74$\\
\cmidrule(lr){1-7}
\rowcolor{tableModerate}
Llama & 4 & 0.5 & \resultink{\textbf{6/6}} & $-7.36\%$  & $+8.98$ & $+6.82$\\
\rowcolor{tableModerate}
      & 8 & 0.5 & \resultink{\textbf{3/3}} & $-7.77\%$  & $+8.01$ & $+4.96$\\
\midrule
Qwen         & 4 & 0.3 & 3/3 & $-13.54\%$ & $+5.75$  & $+3.33$\\
Qwen (code)  & 4 & 0.5 & 0/4 & $-10.27\%$ & $+2.19$  & $-0.85$\\
Qwen         & 4 & 0.7 & 5/6 & $-1.03\%$  & $+25.61$ & $+24.14$\\
Llama        & 4 & 0.7 & 1/6 & $+0.45\%$  & $+71.63$ & $+71.76$\\
\bottomrule
\end{tabular}
\end{table}

We varied these decisions independently on four A800s. Each block replayed one Azure Conversation window~\cite{azure} four ways. In normal mode, CAP16 accepts a busy replica with fewer than 16 outstanding requests. OSR checks each outstanding request, or \emph{resident}, for room to absorb a stall. We paired each test with immediate idle use or bounded waiting.

\emph{The idle rule reversed the energy effect of admission.} On six Qwen2.5-7B windows at load 0.5, switching from CAP16 to resident checks improved interactive service under both rules. The switch cost 40.45\,Wh per replay with immediate idle use but saved 42.14\,Wh with waiting (Table~\ref{tab:headline}, top). With resident checks, waiting cut normal-mode dispatches to idle replicas from 132.3 to 6.2 per replay. All 12 CAP16 blocks at loads 0.3 and 0.5 showed the reversal (Figure~\ref{fig:evaluation-evidence}(a)).

\begin{figure*}[t]
\centering
\includegraphics[width=\textwidth]{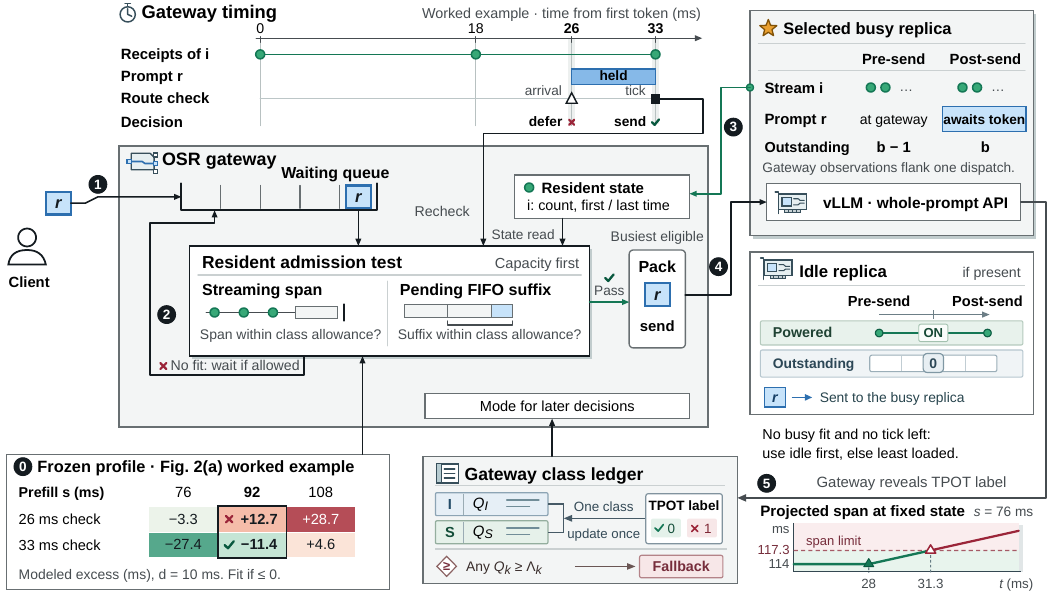}
\caption{Observable Slack Reservation. \textbf{(0)} A frozen profile predicts prefill stall and decode gap. \textbf{(1)} Prompt $r$ joins the queue. \textbf{(2)} The gateway checks capacity, streaming spans and pending prompts in dispatch order. \textbf{(3)} A token receipt changes the margin for a 92\,ms prefill from a 12.7\,ms deficit to an 11.4\,ms surplus (Figure~\ref{fig:fifo}(a)). The inset varies time alone with a 76\,ms prefill. \textbf{(4)} The busiest eligible replica takes $r$. Its idle peer stays powered. \textbf{(5)} Each revealed decoding outcome updates one class balance. Either class can trigger fallback.}
\Description{Steps zero through five show the frozen service profile, prompt arrival, resident admission, recheck using a token receipt, placement on a busy replica while a powered idle peer stays available, and a TPOT label computed at the gateway and recorded in one class balance. The top timeline starts at the resident's first token. For the 26 ms snapshot and 76 ms prefill, projected span is flat at 114 ms through time 28 ms and reaches the 117.3 ms span limit at time 31.3 ms if no state changes. Triangles mark these times.}
\label{fig:overview}
\end{figure*}

A single stream can veto a placement. Time alone cannot lift that veto, but a token receipt can (Figure~\ref{fig:overview}).

OSR estimates each stream's tolerance for a stall and the work behind each pending prompt. It packs onto the busiest qualifying replica or rechecks if time permits. An idle pool takes the prompt at once. Excess decoding misses trigger least-loaded routing.

ServiceDebt predicts how existing work delays an arrival~\cite{servicedebt}. OSR checks how the arrival affects residents. Nimbus can wait before offloading to a remote provider~\cite{nimbus}. We study waiting within a fixed pool of powered GPUs.

Could counts suffice? CAP12, the closest of five caps screened on hardware, reproduced the reversal in six more blocks. A phase-count rule (AGG) also reversed the sign against CAP16 on three Qwen windows.

With equal waiting allowances at Conversation load 0.5, OSR saved 6.46\% over CAP16 on nine Qwen windows and 7.36\% on six Llama-3.1-8B windows on four A800s. On eight GPUs it saved 10.88\% and 7.77\% over three windows per model. In all 21 pairs, more interactive (I) and standard (S) requests met both time-to-first-token (TTFT) and time-per-output-token (TPOT) targets. Doubling the pool doubles target work. We compare within each pool (Table~\ref{tab:headline}).

Our initial archive covers 360 replays, 746.26 GPU-hours and 1.572 billion generated tokens. Including development and validation, we estimate total use at over 2,000 GPU-hours. We make three contributions.
\begin{itemize}
\item In 18 blocks at loads 0.3 and 0.5 across nine trace starts, resident checks raised energy relative to a cap with immediate idle use and lowered it with waiting.
\item We derive a test from replica totals and three extrema per class. Any fixed rule on phase counts and pending volume disagrees on at least 6.44\% of reconstructed busy-replica checks. OSR saved energy over AGG in 15 of 18 pairs at load 0.5. In nine of those 15, neither class lost joint attainment. Interactive p99 TTFT rose in all 18.
\item We identify two limits. At load 0.7, Llama used 0.45\% more energy under OSR than under patient CAP16. After a peak, decoding misses kept OSR in fallback long after the queue emptied.
\end{itemize}

\section{Observable Slack Reservation}
\label{sec:design}
\subsection{What the gateway observes}
Each GPU hosts one replica. OSR sees the arriving prompt's length, service class and declared output limit. It tracks logical dispatches and token receipts, without consulting actual output lengths, engine batches or iteration times. A resident is pending until its first token reaches the gateway and streaming thereafter. Network and buffering delays affect the observations the policy acts on and the service the client sees.

A prefill can stall the next decode step, while an extra sequence can lengthen subsequent steps. We estimate both costs offline. Since continuous batching changes the active set as requests enter and leave~\cite{orca,pagedattention}, the gateway projects only a short horizon and recomputes it at each check.

The two service classes have different latency targets. For request $i$, let $a_i$ be its scheduled arrival and $f_i$ and $c_i$ its first and final token receipt times. For a reply of $m_i\ge2$ tokens, we measure
\begin{equation}
    \mathrm{TTFT}_i=f_i-a_i,\qquad
    \mathrm{TPOT}_i=(c_i-f_i)/(m_i-1).
    \label{eq:metrics}
\end{equation}

Joint attainment divides the number of complete replies meeting both targets by all planned arrivals. A successful one-token reply meets its TPOT target by convention. We also report the fraction of revealed outcomes that miss the class TPOT target. This second metric can look good even if many users wait too long for a first token.

\begin{figure}[t]
\centering
\includegraphics[width=\columnwidth]{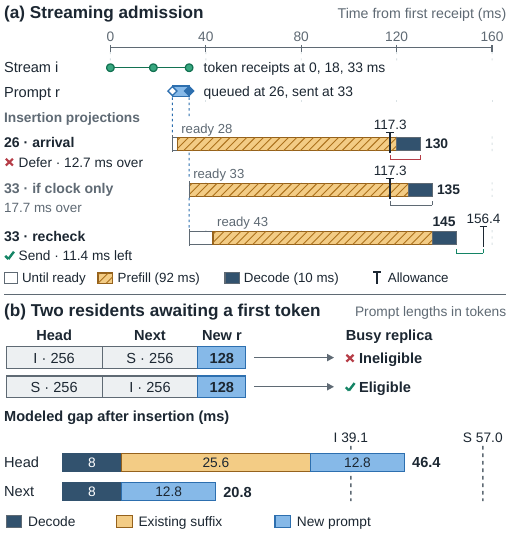}
\caption{Two insertion tests. (a) All projections share a clock starting at the resident's first token. At 33\,ms, advancing time alone leaves the prompt over budget. The third receipt increases the allowance enough to admit the same 92\,ms prefill. (b) With the same two residents and the same new prompt, FIFO order determines which class absorbs the longer prefill suffix.}
\Description{On a common time axis, the gateway defers the new prompt at 26 ms and rechecks at 33 ms. The arrival projection ends at 130 ms against an allowance of 117.3 ms. At 33 ms the old-state projection ends at 135 ms with the same allowance. With the third receipt, the projection ends at 145 ms against 156.4 ms. In the separate FIFO test, the modeled head and tail gaps are 46.4 and 20.8 ms against class limits of 39.1 and 57.0 ms.}
\label{fig:fifo}
\end{figure}

Figure~\ref{fig:fifo} illustrates how each kind of resident can rule out a placement.

\subsection{Testing an insertion}
In normal mode, consider inserting $x$ prompt tokens on a replica with $b-1$ residents. Resident $i$ has prompt length $p_i$ and $g_i$ observed output tokens. Let $P=\sum_{i:g_i=0}p_i$ and $Z=\sum_i(p_i+g_i)$. The insertion adds $x$ to both pending work $P$ and context $Z$. For a horizon of $h$ decode steps, set $n=h-1$. The predicted prefill stall $s$ and decode gap $d$ are
\begin{align}
    s&=\gamma(P+x), \nonumber\\
    d&=\beta_0+\beta_1 b+\beta_2(Z+x+bn/2)/1000 .
    \label{eq:profile}
\end{align}
Here $\gamma$ is time per prefill token and $\beta_0,\beta_1,\beta_2$ are decode coefficients. We fix $h=2$, projecting one further gap beyond the next decode opportunity. OSR first checks $b\le64$. It then tests existing residents' projected TPOT. The candidate adds work but its own TPOT target does not enter either test. A stream may also finish before the projected horizon.

\lead{Streaming residents} For class $k$, let $\tau_k$ be its average TPOT target. For a resident with $g_i>0$, let $l_i$ be its latest token receipt. With current time $t$, the projected next decode opportunity is no earlier than either $t$ or $l_i+d$. OSR charges the prefill stall and the remaining decode horizon against that stream's span allowance:
\begin{equation}
  \max(t,l_i+d)+s+nd-f_i\ \le\ \tau_k(g_i+n).
  \label{eq:stream}
\end{equation}
The right-hand side covers $g_i-1$ gaps between received tokens, one gap to the next token, and $n$ further gaps in the projection. The left-hand side measures elapsed time from the first receipt to the end of that horizon. Solving Eq.~\eqref{eq:stream} for $s$ gives the longest stall the stream can absorb at the candidate's predicted $d$. Figure~\ref{fig:fifo}(a) holds $d=10$\,ms. At arrival, the stall budget is $117.3-28-10=79.3$\,ms, below the 92\,ms prefill. At the next check, the third receipt adds 39.1\,ms to the allowance and moves the next opportunity from 28 to 43\,ms. The resulting budget is 103.4\,ms, enough to admit the prompt. With the old snapshot at 33\,ms, it would instead fall to 74.3\,ms.

\lead{Residents awaiting a first token} OSR sorts pending residents by logical dispatch time, breaking ties by request ID, then appends the candidate. This proxy for FIFO service can differ from actual engine order. Let $C_i$ sum prompt lengths through pending resident $i$ in that order. OSR requires
\begin{equation}
       \gamma(P-C_i+x)+nd\ \le\ n\tau_k .
       \label{eq:pending}
\end{equation}
The suffix $P-C_i+x$ includes the candidate and all pending work behind $i$. Each resident must have room for its projected burden.

Figure~\ref{fig:fifo}(b) illustrates why dispatch order enters the test. Hold the figure's decode gap at 8\,ms and prefill slope at 0.1\,ms/token. With two 256-token residents, an interactive request at the head must absorb the second prompt and the new $x$ tokens. It allows $x\le(39.1-8)/0.1-256=55$. With the standard request first, the head allows up to 234 tokens and the interactive tail allows 311. Thus \emph{every} integer prompt length from 56 through 234 distinguishes the two orders even though the phase counts, class counts and pending volume match. The online rule recomputes $d$ for each candidate. Section~\ref{sec:aggregate} tests the value of resident state on hardware.

\lead{A compact representation}
For each class with streaming residents, define two minima,
\begin{equation}
\begin{aligned}
 A_k&=\min_{i:k_i=k,\,g_i>0}(f_i+\tau_k g_i),\\
 B_k&=\min_{i:k_i=k,\,g_i>0}(f_i+\tau_k g_i-l_i).
\end{aligned}
\label{eq:minima}
\end{equation}
Expanding the maximum in Eq.~\eqref{eq:stream} gives one check per minimum. At a fixed snapshot, all streaming residents of class $k$ pass exactly when
\begin{equation}
 t+s+nd\le A_k+n\tau_k,\qquad
 s+(n+1)d\le B_k+n\tau_k .
\label{eq:summary}
\end{equation}
The minima need not come from the same stream. Since $\gamma\ge0$, the smallest pending $C_i$ gives the tightest Eq.~\eqref{eq:pending} within a class. With shared class targets, fixed $h$ and the replica totals, these extrema are equivalent to testing all residents in real arithmetic. Empty groups impose no constraint. The implementation scans residents and sorts pending prompts. This equivalence concerns the decision at a snapshot, leaving the cost of maintaining the extrema open.

At fixed $d$, solving Eq.~\eqref{eq:summary} for the prefill stall gives the admission limit for streaming class $k$,
\begin{equation}
 s\le n(\tau_k-d)+\min\{A_k-t,\ B_k-d\}.
 \label{eq:stall}
\end{equation}
For a fixed candidate and snapshot, only $A_k-t$ changes in Eq.~\eqref{eq:stall}. It decreases with time, so a failed test cannot pass until a receipt, completion or other state change. Equally loaded replicas can have different stall limits, and OSR recomputes $d$ for each $x$.

\subsection{Dispatch, waiting, and fallback}
In normal mode OSR ranks eligible busy replicas by decreasing occupancy, breaking ties by replica index. It dispatches immediately if the pool is idle. If some replicas are busy but none qualifies, OSR may defer even with an idle peer. It can do so only when $t+\delta\le a_i+W_k$, with tick $\delta$ and class allowance $W_k$. Otherwise it uses an idle replica if available, or the least loaded replica even if it failed admission. This bounds voluntary deferral at a check. Scheduling delays can make the check itself late.

Both idle rules check busy replicas first and can defer when all are busy. They differ only when no busy replica qualifies and an idle peer is available. The \emph{immediate} rule takes it on that pass. The \emph{patient} rule can wait. The resulting states can differ for the rest of the replay.

Let $u_i$ denote logical dispatch and $L_i=f_i-u_i$. Then $\mathrm{TTFT}_i=(u_i-a_i)+L_i$. Gateway wait $u_i-a_i$ includes injection lag. Setting $W_k$ equal to the TTFT target $T_k$ can leave almost no time for $L_i$. A sufficient TTFT check would require a valid upper bound $U_i\ge L_i$ and $u_i+U_i\le a_i+T_k$.

\lead{Delayed decoding feedback}
Each class has a balance $Q_k$, initially zero unless explicitly seeded. On revealing a TPOT outcome $\ell$ (1 for a miss, 0 otherwise), the gateway applies $Q_k\leftarrow[Q_k+\ell-\alpha_k]_+$ exactly once, where $[z]_+=\max(0,z)$ and $\alpha_k$ is the miss budget. Completion reveals the outcome. A reported stream failure counts as a miss. A 200\,ms poll can reveal a miss early if even the maximum reply length would leave TPOT over target. At $\alpha_I=0.05$, one miss takes 19 successes to offset.

If any $Q_k\ge\Lambda_k$, all classes use fallback. It bypasses the resident tests and picks the least loaded replica below the fallback cap. If none exists, it defers while another tick fits, then forces dispatch to the least loaded replica. Neither the fallback cap nor the engine's sequence limit bounds the number awaiting revelation.

\lead{Accounting and recovery} In exact arithmetic, index one class by reveal order from balance $Q_0$. Let $V_N=\sum_{j=1}^N\ell_j$ and $r_j=[\alpha-Q_{j-1}-\ell_j]_+$. Summing the updates gives
\begin{equation}
 V_N-\alpha N=Q_N-Q_0-\sum_{j=1}^N r_j\le Q_N-Q_0 .
\label{eq:ledger}
\end{equation}
For $N>0$ this bounds the revealed miss fraction by $\alpha+(Q_N-Q_0)/N$. To eliminate $Q_N$, suppose $0\le Q_0<\Lambda$ and each dispatch sees the current balances. Assume that at every event cut at most $P_{\max}$ dispatched requests of this class await a label. Also assume a common $K\ge0$ for every contiguous event interval in which all dispatches use fallback. Of the $m$ requests of this class both dispatched and revealed in that interval, at most $\alpha m+K$ miss. Then
\begin{equation}
   V_N/N\ \le\
   \alpha+\{\Lambda+K+(1-\alpha)P_{\max}\}/N .
   \label{eq:budget}
\end{equation}
If $Q_N<\Lambda$, Eq.~\eqref{eq:ledger} suffices. Otherwise take the last cut with $Q<\Lambda$ before reveal $N$. The next event is a threshold-crossing reveal. From that reveal through $N$, reflection is inactive and every subsequent dispatch uses fallback. Requests awaiting a label at the cut, including the crossing request, contribute at most $(1-\alpha)P_{\max}$ to the increase. Later dispatches revealed by $N$ contribute at most $K$. Substitution gives Eq.~\eqref{eq:budget}.

A low mean miss rate implies neither uniform bound. Starting at $q\ge\Lambda$, even a perfect sequence needs strictly more than $(q-\Lambda)/\alpha$ reveals to bring this class below $\Lambda$ for $\alpha>0$. If this class receives no further labels, all classes remain in fallback. A pause in arrivals alone need not cause this lockout, since outstanding labels can still arrive. Equation~\eqref{eq:budget} bounds revealed misses under the stated assumptions. It gives no deadline for recovery or first-token service.

\section{Implementation and Experimental Method}
\label{sec:setup}
\lead{Gateway} A Python asyncio router sends prompts to vLLM and timestamps received chunks. Arrivals, completions and 50\,ms ticks trigger passes ordered by deadline, arrival and request ID. Each pass freezes time but updates occupancy per assignment. Receipts affect the next pass. Sends await the event loop, so $L_i$ includes scheduling, transport, queueing and prefill.

Binary rounding can delay fallback. Offline replay reproduced every mode in the 68 runs of Table~\ref{tab:absolute}. With labels and reveal order fixed, counting in units of 0.05 would move one OSR and 769 CAP16 dispatches into fallback out of 1,424,690 per policy.

\lead{Replicas} We use four of eight A800-SXM4-80GB GPUs on one host, or all eight for the scale check. Each stays powered at a 400\,W cap and hosts one BF16 Qwen2.5-7B-Instruct or Llama-3.1-8B-Instruct replica. We configured vLLM~\cite{pagedattention} (v0.25.1) with chunked prefill, 2,048 context tokens, 64 sequences, 4,096 batched tokens, 0.85 GPU memory utilization and no prefix caching.

\lead{Service profiles} We profiled Llama locally and Qwen on another A800 host. We fit median decode gaps against batch size and total context on 512-token outputs, and first-token latency against prompt length on single requests with an intercept for fixed costs. Only the slope enters the incremental stall in Eq.~\eqref{eq:profile}. Qwen/Llama decode intercepts were 9.93/10.41\,ms and prefill slopes 59.4/60.3\,ms per thousand tokens. Median relative errors of 0.85/1.28\% on the 240 fitted gaps per model give no stream-level bound under mixed traffic.

\lead{Fixed-work traces} Azure's 2024 Conversation and Code traces~\cite{azure} supply arrivals and token counts. IDs deterministically assign about 30\% of requests to I and the rest to S. We synthesize token IDs, cap inputs and outputs at 1,536 and 512 tokens and enforce trace-derived output lengths with \texttt{ignore\_eos}. Routing sees only the declared 512-token limit. This excludes natural stopping and prefix reuse.

All twelve replays of two BurstGPT windows~\cite{burstgpt}, peaking near 700 arrivals/s versus about 40 for Conversation, failed the injection check and give no policy comparison.

\lead{Nominal load} At load $L$ on $G$ GPUs we take the shortest span from a fixed start reaching $1{,}800GL$ profiled GPU-seconds and rescale arrivals to 1,800\,s. Both models use the frozen Qwen profile at batch size 32 to size spans and their own profiles to route. Load 0.5 targets 900 GPU-seconds per replica. Utilization depends on placement.

\begin{figure}[t]
\centering
\includegraphics[width=\columnwidth]{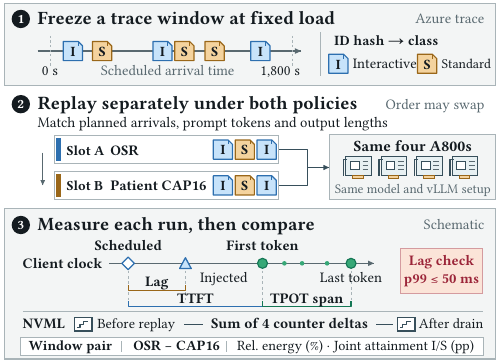}
\caption{Paired hardware replay. Both policies receive the same scheduled workload. The client uses injection times for replay quality control and token receipts for latency. NVML measures four-GPU energy from before replay through cohort drain. The comparison pairs the two arms by trace window.}
\label{fig:replay-pair}
\Description{A fixed arrival schedule and class assignment feed two sequential policy runs on the same four GPUs. Each arm records scheduled arrival, injection, first and last token receipts, and NVML energy before the run and after the final response drains. The 50 millisecond p99 injection-lag check screens runs before comparison.}
\end{figure}

\lead{Matched replay} Policies run sequentially on the same devices with identical arrivals, requests and engine settings (Figure~\ref{fig:replay-pair}). We vary order within later blocks. In the hardware screen, its held-out tests and the new factorial blocks, the two models run concurrently on disjoint four-GPU pools. Injection lag runs from scheduled arrival to client enqueue. TTFT starts at scheduled arrival, so slow injection counts against service. We meter until the cohort drains.

\lead{Targets} For I/S, both the TTFT targets and waiting allowances are 0.5/2.0\,s. TPOT miss budgets are 5/10\%. We set the TPOT targets from the 97.5th percentile under simulated least-loaded routing on development traffic, at load 0.5 for I and 0.7 for S. They are 39.1/57.0\,ms on Qwen and 43.2/60.6\,ms on Llama. These are experimental targets. Either balance reaching 5 triggers fallback with a cap of 12 on Qwen or 8 on Llama.

\lead{Static controls} A busy replica qualifies below $B$ outstanding requests. We simulated $B\in\{4,8,12,16,24,32,48,64\}$ on seven calibration windows at loads 0.5 and 0.7. Each class had to meet its TPOT budget in every window and trail least-loaded mean joint attainment by at most one point at each load. All failed. The smallest worst deficit selected CAP16 for both models.

We then screened patient caps 12, 16, 20, 24 and 32 on hardware at 0.5 using two development windows. We applied the same budget and one-point tests relative to patient OSR. Even the closest cap, 12, exceeded the tolerance by 3.69 points on Qwen and 5.29 on Llama. We retain it as a second control. We did not screen caps below 12 on hardware. Neither screen yields a service-matched cap.

\lead{Isolating the two decisions} We cross resident and cap admission with immediate or patient use of an available idle replica. Both rules can defer when all replicas are busy. All four arms pack onto the busiest eligible replica and share fallback. Our aggregate control (AGG) replaces per-resident tests with phase counts. The original simulation criteria selected fewer than 24 streaming requests for Qwen and 32 for Llama, no pending resident and at most 2,048 pending tokens including the candidate. The last test is redundant with no pending resident and the 1,536-token input cap. Qwen met all criteria. Llama used the smallest shortfall.

A timing control preserves progress and FIFO order but substitutes class and token-bin medians from least-loaded simulation for observed decode gaps and ages of the last receipt. Bins below 30 samples use class medians.

\begin{table*}[t]
\centering
\caption{Absolute results for the 34 four-GPU pairs in Table~\ref{tab:headline}. Cap is the equally patient CAP16. Values are window means. Gray marks conversation at loads 0.3 and 0.5. Bold marks lower energy. A budget pass meets both classes' TPOT miss budgets.}
\label{tab:absolute}
\resulttable
\begin{tabular}{lcc rr rr rr rr}
\toprule
\rowcolor{tableHeader}
 & & & \multicolumn{2}{c}{\thlabel{Energy (kWh)}} & \multicolumn{2}{c}{\thlabel{Joint I (\%)}} & \multicolumn{2}{c}{\thlabel{Joint S (\%)}} & \multicolumn{2}{c}{\thlabel{Budget passes}}\\
\rowcolor{tableSubhead}
\thlabel{Model} & \thlabel{Load} & \thlabel{Pairs} & \thlabel{OSR} & \thlabel{Cap} & \thlabel{OSR} & \thlabel{Cap} & \thlabel{OSR} & \thlabel{Cap} & \thlabel{OSR} & \thlabel{Cap}\\
\midrule
\rowcolor{tableModerate}
Qwen2.5-7B   & 0.3 & 3 & \resultink{\textbf{0.4281}} & 0.4958 & 99.84 & 94.08 & 99.96 & 96.64 & 3/3 & 3/3\\
\rowcolor{tableModerate}
             & 0.5 & 9 & \resultink{\textbf{0.5846}} & 0.6255 & 99.92 & 94.68 & 99.97 & 96.61 & 9/9 & 9/9\\
\quad code   & 0.5 & 4 & \resultink{\textbf{0.6465}} & 0.7205 & 94.95 & 92.75 & 97.30 & 98.14 & 2/4 & 0/4\\
             & 0.7 & 6 & \resultink{\textbf{0.7235}} & 0.7310 & 99.89 & 74.28 & 99.94 & 75.80 & 6/6 & 6/6\\
\rowcolor{tableModerate}
Llama-3.1-8B & 0.5 & 6 & \resultink{\textbf{0.5933}} & 0.6405 & 99.89 & 90.90 & 99.96 & 93.14 & 6/6 & 6/6\\
             & 0.7 & 6 & 0.7487 & \resultink{\textbf{0.7454}} & 82.41 & 10.78 & 82.59 & 10.82 & 5/6 & 0/6\\
\bottomrule
\end{tabular}
\end{table*}

\lead{Measurement} Let $e_j^0,e_j^1$ be cumulative NVML readings in mJ on GPU $j$ before replay and after drain. Pool energy is $\sum_{j=1}^{G}(e_j^1-e_j^0)/(3.6\times10^9)$ kWh, including idle devices and excluding the host and cooling. We average within-pair percentage changes in energy and percentage-point differences in attainment, weighting windows equally. Both arms of a fixed-work comparison must pass the 50\,ms p99 injection-lag check. The original series replaced runs interrupted by lag or GPU process changes. Later incomplete blocks are reported separately. Missing and unsuccessful responses count against joint attainment.

\lead{Matched windows} Table~\ref{tab:headline} uses four-GPU W03, W11, W19, W01, W07 and W14 at 0.5 and 0.7 on both models. Qwen adds W04, W05 and W20 at 0.5, W03, W11 and W19 at 0.3 and four Code windows at 0.5. We keep later hardware tests separate. Models share trace starts.

For comparator $C$, Table~\ref{tab:headline} averages $100(E_{\mathrm{OSR},w}/E_{C,w}-1)$ over windows $w$, which can differ from a ratio of means in Table~\ref{tab:absolute}. We report descriptive comparisons by window. Runs sharing a trace start are dependent, as are requests sharing a queue.
\section{Evaluation}
\label{sec:evaluation}

\subsection{Energy and service at moderate load}

OSR improved all three measures over equally patient CAP16 in every four-GPU Conversation pair at loads 0.3 and 0.5 (Table~\ref{tab:absolute}). Output counts matched and both policies met both TPOT budgets. At 0.5, leaving out one window at a time gives 5.91--6.94\% savings on Qwen and 7.18--7.59\% on Llama. At 0.3, Qwen saved 13.54\% (10.77--18.06\% per window).

\lead{Held-out comparison} On W02, W10 and W18 at 0.5, both models ran OSR, CAP16, CAP12 and AGG. OSR saved 7.80\% on Qwen and 8.83\% on Llama over CAP16 and 9.60\% and 13.92\% over CAP12. Both classes gained in every cap comparison. All 24 runs met both TPOT budgets.

\lead{Eight replicas}
At load 0.5 we replayed W03, W11 and W19 on all eight A800s in one session per model and window (71,055--77,359 requests). We required each model to save over 1\% on average and lower energy without reducing either class's attainment in at least two windows. OSR improved all three metrics in all six pairs (Table~\ref{tab:eight-replicas}).

\begin{table}[t]
\centering
\caption{Paired results at load 0.5 on eight A800s. Energy gives the change from patient CAP16 to OSR. Joint attainment shows both policies in that order.}
\label{tab:eight-replicas}
\resulttable
\setlength{\tabcolsep}{2.0pt}
\begin{tabular}{@{}llrrr@{}}
\toprule
\rowcolor{tableHeader}
\thlabel{Model} & \thlabel{Window} & \thlabel{Energy} & \thlabel{Joint I (\%)} & \thlabel{Joint S (\%)}\\
\midrule
Qwen  & W03 & \resultink{$\mathbf{-11.64\%}$} & $95.00\to99.75$ & $97.11\to99.96$\\
      & W11 & \resultink{$\mathbf{-10.14\%}$} & $94.52\to99.75$ & $97.15\to99.88$\\
      & W19 & \resultink{$\mathbf{-10.85\%}$} & $94.78\to99.81$ & $97.24\to99.87$\\
\midrule
Llama & W03 & \resultink{$\mathbf{-9.11\%}$} & $91.69\to99.81$ & $95.22\to99.93$\\
      & W11 & \resultink{$\mathbf{-8.83\%}$} & $92.65\to99.67$ & $96.02\to99.86$\\
      & W19 & \resultink{$\mathbf{-5.38\%}$} & $90.76\to99.66$ & $93.46\to99.81$\\
\bottomrule
\end{tabular}
\end{table}

The metering spans in each pair differed by less than 0.85\,s, while mean pool power fell by 132--272\,W. Both policies met both TPOT budgets in all twelve runs. Interactive p99 TTFT was 293--331\,ms under OSR and 561--769\,ms under CAP16, on opposite sides of the 500\,ms target. OSR never entered fallback. CAP16 spent 7.8--26.3\% of each replay there.

\lead{Gateway cost}
We time a full queue pass, including all requests reconsidered. On four replicas at Conversation load 0.5, the median per-run p99 was 0.23\,ms for OSR and 0.12\,ms for CAP16 on Qwen (0.34 and 0.14\,ms on Llama). With eight replicas, p99 was 0.82--1.65\,ms for OSR and 0.29--0.33\,ms for CAP16. OSR p99.9 was 1.49--2.43\,ms, yet one pass lasted 318\,ms. Injection lag passed the p99 check (30.6--44.5\,ms) but exceeded 50\,ms for 0.35--0.60\% of arrivals under OSR and 0.67--0.87\% under CAP16.

\begin{figure}[t]
\centering
\includegraphics[width=\columnwidth]{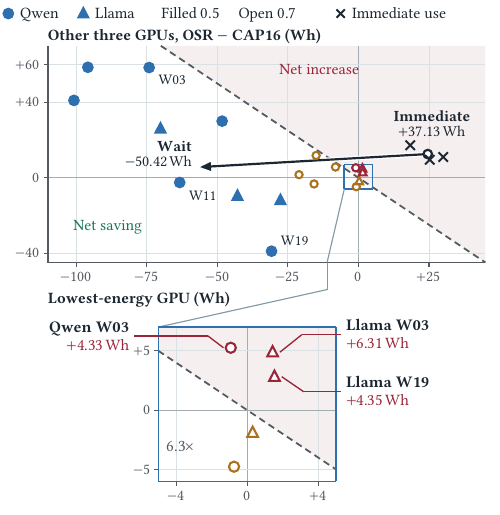}
\caption{Four-GPU energy change on conversation traces at loads 0.5 and 0.7 for Qwen W01, W03, W07, W11, W14, W19 and Llama W03, W11, W19. Both axes are OSR minus CAP16. The lowest-energy GPU is selected independently in each run. OSR saves energy when $x+y<0$. The arrow connects immediate and bounded-wait means for Qwen W03, W11, W19 at load 0.5. The inset labels the three increases among the plotted load-0.7 pairs.}
\Description{The horizontal axis is the energy difference on the lowest-energy GPU. The vertical axis gives the difference on the other three. All nine moderate-load pairs with waiting save energy. Of nine high-load pairs, three consume more under OSR: Qwen W03 by 4.33 Wh, Llama W03 by 6.31 Wh, and Llama W19 by 4.35 Wh. The other six save energy.}
\label{fig:window-energy}
\end{figure}

\lead{First-token and decoding gains} On four GPUs at Conversation load 0.5, fewer decoding-only misses account for 3.98 of the 5.24 points gained by interactive Qwen users. On Llama, first-token-only misses account for 5.13 of 8.98 points, versus 3.36 from decoding alone. Table~\ref{tab:miss-split} separates these categories from requests that missed both targets.

\begin{table}[t]
\centering
\caption{What changed joint attainment on four GPUs at load 0.5? TTFT and TPOT count misses of that target alone. Each miss column gives CAP16 minus OSR in percentage points. Their sum is the joint-attainment gain, up to rounding.}
\label{tab:miss-split}
\resulttable
\setlength{\tabcolsep}{2.1pt}
\begin{tabular}{llrrrr}
\toprule
\rowcolor{tableHeader}
\thlabel{Model, trace} & \thlabel{Class} & \thlabel{TTFT} & \thlabel{TPOT} & \thlabel{Both} & \thlabel{Joint}\\
\midrule
Qwen, conv. & I & $+0.98$ & \resultink{$\mathbf{+3.98}$} & $+0.28$ & $+5.24$\\
            & S & $+0.88$ & \resultink{$\mathbf{+2.33}$} & $+0.15$ & $+3.36$\\
Llama, conv. & I & \resultink{$\mathbf{+5.13}$} & $+3.36$ & $+0.49$ & $+8.98$\\
             & S & \resultink{$\mathbf{+4.73}$} & $+1.80$ & $+0.29$ & $+6.82$\\
Qwen, code & I & $-1.96$ & \resultink{$\mathbf{+4.25}$} & $-0.09$ & $+2.19$\\
           & S & \resultink{$\mathbf{-1.86}$} & $+1.08$ & $-0.06$ & $-0.85$\\
\bottomrule
\end{tabular}
\end{table}

\lead{Energy by device rank} We rank the four GPUs by energy separately in each replay. On the nine Qwen pairs, OSR used 72.42\,Wh less on the lowest-ranked device and 31.53\,Wh more on the other three, saving 40.89\,Wh on average. The Llama changes were $-59.24$ and $+12.07$\,Wh. Figure~\ref{fig:window-energy} plots the original subset. The rank split is consistent with concentrating work, although device counters cannot separate prefill from decode energy.

\subsection{Separating admission from waiting}
\label{sec:waiting}

\begin{figure*}[t]
\centering
\includegraphics[width=\textwidth]{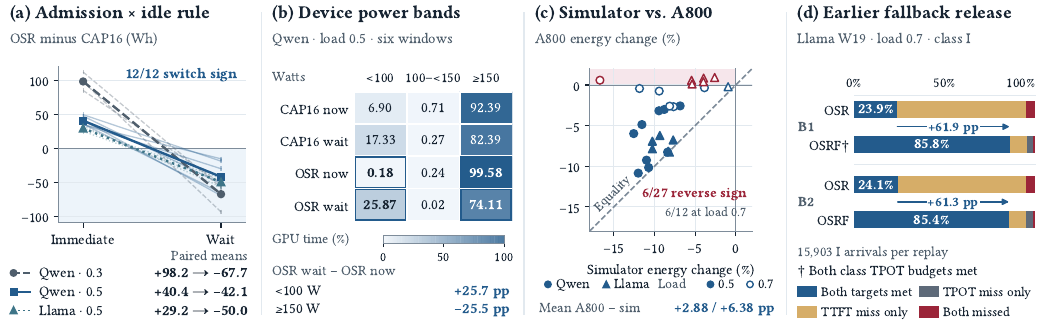}
\caption{Bounded waiting and its limits. (a) Paired OSR minus CAP16 energy in 12 factorial blocks. Thin lines show blocks and thick lines show cohort means. (b) Share of GPU time per NVML power band, six Qwen load-0.5 windows. (c) CAP16-relative energy changes in 27 matched pairs in simulation and on four A800s. (d) Llama W19 class-I outcomes with the original and earlier fallback release. Both classes meet their decoding budgets in only the first OSRF repeat.}
\Description{In all twelve factorial blocks the OSR energy difference crosses zero when waiting is allowed. OSR device time below 100 watts rises from 0.18 to 25.87 percent. Six simulation-to-hardware energy differences change sign at load 0.7. In the two W19 repeats, earlier release raises class-I joint attainment from 23.9 to 85.8 percent and from 24.1 to 85.4 percent.}
\label{fig:evaluation-evidence}
\end{figure*}

Fix the model, load and window. Let $E_{a,r}$ denote pool energy under admission test $a$ and idle rule $r$. For reference cap $B$ (initially 16), compute
\begin{equation}
\begin{aligned}
 D_r &= E_{\mathrm{OSR},r}-E_{B,r},\\
 \Delta &= D_{\mathrm{wait}}-D_{\mathrm{immediate}}.
\end{aligned}
\label{eq:interaction}
\end{equation}
In Eq.~\eqref{eq:interaction}, both contrasts can be positive even when $\Delta<0$. A reversal requires $D_{\mathrm{immediate}}>0$ and $D_{\mathrm{wait}}<0$. Figure~\ref{fig:evaluation-evidence}(a) shows 12 four-arm blocks drawn from six distinct Conversation trace starts. All 48 runs met both TPOT budgets.

On six Qwen windows at load 0.5, resident admission raised interactive joint attainment under either rule, from 94.53\% to 99.99\% with immediate idle use and from 94.64\% to 99.93\% with waiting (Table~\ref{tab:factorial}). Energy moved in opposite directions. Mean $D$ went from $+40.45$ to $-42.14$\,Wh. The interaction averaged $-82.58$\,Wh using unrounded values and $-77.60$\,Wh on the three windows with a reversal criterion fixed before replay. Llama at 0.5 showed $+29.18$ versus $-49.96$\,Wh in three blocks with all four arms run together. Qwen at 0.3 showed $+98.24$ versus $-67.68$\,Wh.

With admission fixed, waiting saved 49.57\,Wh for CAP16 and 132.15\,Wh for OSR on those six Qwen windows. Their difference measures the interaction. Only 42.14\,Wh is the advantage of OSR when both can wait.

\begin{table}[t]
\centering
\caption{Mean outcomes by admission test and idle rule. Qwen at 0.5 uses W03, W11, W19, W04, W05 and W20. Other rows use W03, W11 and W19. Gray rows allow waiting. Bold marks lower energy within an idle rule. I/S give joint attainment. Empty counts normal dispatches to idle replicas.}
\label{tab:factorial}
\resulttable
\setlength{\tabcolsep}{1.4pt}
\begin{tabular}{llrrrr}
\toprule
\rowcolor{tableHeader}
\thlabel{Admission} & \thlabel{Idle rule} & \thlabel{GPU Wh} & \thlabel{I (\%)} & \thlabel{S (\%)} & \thlabel{Empty}\\
\midrule
\multicolumn{6}{l}{\emph{Qwen, load 0.5, six windows}}\\
CAP16 & Immediate & \resultink{\textbf{675.33}} & 94.526 & 97.172 & 129.7\\
OSR   & Immediate & 715.77 & 99.991 & 99.996 & 132.3\\
\rowcolor{tableModerate}
CAP16 & Wait & 625.76 & 94.636 & 96.600 & 24.0\\
\rowcolor{tableModerate}
OSR   & Wait & \resultink{\textbf{583.63}} & 99.927 & 99.971 & 6.2\\
\midrule
\multicolumn{6}{l}{\emph{Llama, load 0.5, three windows}}\\
CAP16 & Immediate & \resultink{\textbf{687.97}} & 88.445 & 91.745 & 132.0\\
OSR   & Immediate & 717.15 & 99.985 & 99.999 & 90.3\\
\rowcolor{tableModerate}
CAP16 & Wait & 641.49 & 90.100 & 92.155 & 32.7\\
\rowcolor{tableModerate}
OSR   & Wait & \resultink{\textbf{591.53}} & 99.867 & 99.966 & 6.0\\
\midrule
\multicolumn{6}{l}{\emph{Qwen, load 0.3, three windows}}\\
CAP16 & Immediate & \resultink{\textbf{546.49}} & 94.486 & 97.070 & 131.3\\
OSR   & Immediate & 644.73 & 100.000 & 99.998 & 653.3\\
\rowcolor{tableModerate}
CAP16 & Wait & 495.81 & 94.083 & 96.636 & 25.3\\
\rowcolor{tableModerate}
OSR   & Wait & \resultink{\textbf{428.13}} & 99.836 & 99.965 & 9.3\\
\bottomrule
\end{tabular}
\end{table}

All 12 OSR--CAP16 blocks at these two loads crossed zero, with interactions from $-191.53$ to $-50.42$\,Wh. Although all arms used the same fallback rule, neither OSR arm entered fallback, while CAP16 spent 6.69--43.03\% of replay there. The contrast includes this downstream response. It cannot assign a marginal energy cost to a single rejected insertion.

\lead{Testing a lower cap} On W06, W16 and W17 at 0.5 we repeated the four-way test with CAP12. Mean $D$ moved from $+20.08$ to $-63.97$\,Wh on Qwen and from $+4.38$ to $-93.06$\,Wh on Llama. All six blocks reversed and all 24 runs met both TPOT budgets. The Llama immediate contrasts ($+3.49$ to $+5.13$\,Wh) vanish under opposing per-arm perturbations of 0.245--0.359\%. Nulling the interaction takes over 2.94\% in every block. These are sensitivity thresholds, not meter error estimates. The 18 blocks used nine trace starts. Against patient CAP12, patient OSR improved joint attainment in both classes in every block. Against immediate OSR, waiting saved 16.79--19.22\% but lowered both classes' attainment in five blocks, by at most 0.143 points.

In the three original Llama blocks the higher-energy arm always ran later. In the CAP12 test it ran later in six of 12 comparisons, yet all six blocks reversed sign. We also tested CAP16 in both orders on W03 and in reverse only on W11. W03 reversed sign in both orders. Two of three sessions overlapped other GPU work, leaving order effects unresolved in isolation.

Why does waiting help? In the original six Qwen blocks at 0.5, normal dispatches to idle replicas fell from 132.3 to 6.2 per OSR replay and energy fell from 715.77 to 583.63\,Wh. Interactive attainment fell 0.06 points. The fraction of GPU time below 100\,W rose from 0.18\% to 25.87\%, versus 17.33\% under patient CAP16 (Figure~\ref{fig:evaluation-evidence}(b)). The power distribution suggests more concentrated work. Idle dispatch counts alone miss its duration. Immediate OSR on Llama used fewer idle placements than immediate CAP16 (90.3 versus 132.0) yet consumed more energy.

\lead{The reversal without per-resident state}
Phase counts also reversed the ordering on Qwen W04, W05 and W20. Against CAP16, AGG used 44.79--60.88\,Wh more with immediate idle use and 14.91--37.33\,Wh less with waiting. All twelve runs met both TPOT budgets. The reversal alone cannot establish a need for individual histories.

\begin{figure}[t]
\centering
\includegraphics[width=\columnwidth]{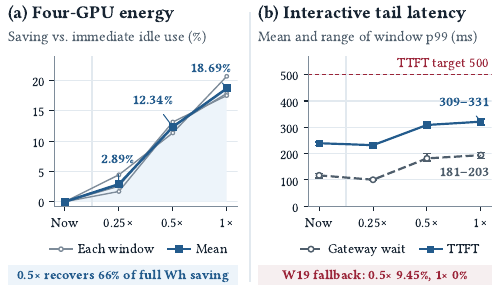}
\caption{Varying waiting with resident admission fixed on three Qwen windows at load 0.5. (a) Within-window four-GPU saving relative to immediate idle use. (b) Mean and observed range of per-window interactive p99 latencies, computed separately for gateway wait and TTFT. \emph{Now} can still defer when no idle replica is available. The other settings scale the I/S allowances (full: 0.5/2.0\,s), with latency targets fixed.}
\Description{Four-GPU energy savings rise with the waiting allowance in all three windows. At full allowance, interactive gateway-wait p99 values are 181 to 203 milliseconds and first-token p99 values are 309 to 331 milliseconds. In W19, half allowance spends 9.45 percent of the replay in fallback and full allowance spends none.}
\label{fig:wait-sensitivity}
\end{figure}

\lead{What the waiting allowance buys}
Figure~\ref{fig:wait-sensitivity} holds OSR admission fixed and varies the allowance on three Qwen conversation windows at load 0.5. The quarter, half, and full allowances saved 2.89\%, 12.34\%, and 18.69\% relative to immediate idle use, averaging within-window percentages. Half the allowance captured 66\% of the mean Wh saved at full allowance. With full allowance, interactive p99 gateway wait was 181--203\,ms and p99 TTFT was 309--331\,ms against a 500\,ms target. Both classes met their TPOT budgets in all twelve runs. In W19, half allowance spent 9.45\% of replay in fallback, whereas full allowance stayed in normal mode.

Each window used less energy as the allowance grew. A longer wait gives a busy replica more time to qualify. Because we ran successive blocks in a fixed order (full, half, immediate, quarter), the measured response also includes between-block variation.

\subsection{How much resident state is useful?}
\label{sec:aggregate}

\lead{What counts conceal} We reconstructed 553,782 normal-mode OSR dispatches in the 15 four-GPU Conversation runs at load 0.5 in Table~\ref{tab:absolute}. All destinations matched the log. We exclude deferrals. At 1,963 dispatches two busy replicas had identical streaming counts, pending counts and pending token volumes including the candidate, yet only one passed. How often must a count rule disagree? Group busy-replica checks by run and by these three inputs. For $a$ passes and $b$ rejections in a group, any fixed binary rule on the inputs disagrees at least $\min(a,b)$ times. Summing gives 106,785 of 1,657,008 checks (6.44\%). A changed check need not change the chosen destination or save energy.

\lead{What the extra state buys} Against equally patient AGG on W02, W10 and W18, OSR saved energy in all six pairs, averaging 3.56\% on Qwen and 3.18\% on Llama. OSR saved 9.42--32.59\,Wh while metering spans differed by at most 0.226\,s. In three pairs one class lost one to four joint successes.

\begin{figure}[t]
\centering
\includegraphics[width=\columnwidth]{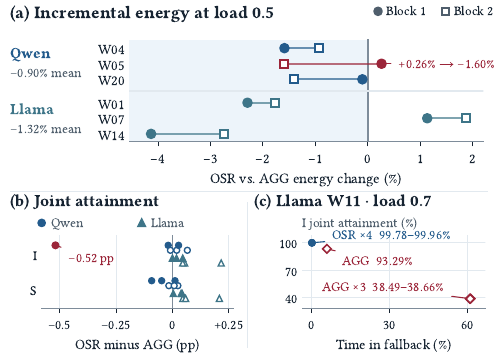}
\caption{Incremental effect of resident state. (a) Paired OSR--AGG energy changes at load 0.5. (b) Joint-attainment changes for the same pairs by class. Filled marks show block 1 and open marks block 2. (c) Four OSR and four AGG replays of Llama W11 at load 0.7, compared across dates. Labels give the counts of closely overlapping points.}
\Description{Paired energy changes differ in both direction and magnitude across windows. Joint-attainment changes at load 0.5 are small on average. At load 0.7, the four OSR W11 replays stayed out of fallback. Three AGG replays spent about 61 percent of their runtime in fallback and had much lower interactive joint attainment.}
\label{fig:resident-state}
\end{figure}

Earlier, we ran Qwen W04, W05, W20 and Llama W01, W07, W14 twice in shuffled order. Mean savings (0.90\% and 1.32\%) fell below the largest between-block shifts (1.86 and 1.40 points, Table~\ref{tab:samechain}). On Qwen W05 the energy difference changed sign ($+0.26\%$ to $-1.60\%$, Figure~\ref{fig:resident-state}(a--b)). AGG alone saved 5.33\% and 5.37\% over CAP16.

Both policies passed a common post hoc screen in all 18 pairs across nine trace starts. Each class met its TPOT budget, reached at least 99\% joint attainment and had p99 TTFT within its 500 or 2,000\,ms target. Neither CAP12 nor CAP16 passed this screen on any of the six W02/W10/W18 pairs. OSR saved energy over AGG in 15 pairs. Requiring both joint rates to hold or improve leaves nine. Standard p99 TTFT improved in 17 pairs, but interactive p99 rose in all 18, from 269.6 to 341.5\,ms on average. Tightening only the interactive p99 limit to 300\,ms admits AGG in 17 pairs and OSR in one. These comparisons use fixed AGG settings selected in simulation.

\begin{table}[t]
\centering
\caption{Repeat blocks at load 0.5. Each model has three windows in two blocks. Energy differences are mean paired OSR changes against the named policy. Lower counts pairs in which OSR used less energy than AGG. Spread is the largest change in a window's OSR--AGG percentage difference between blocks. The Llama CAP16 column includes one later replacement. The llm-d adaptation ran in the Qwen blocks only.}
\label{tab:samechain}
\resulttable
\setlength{\tabcolsep}{2.2pt}
\begin{tabular}{lrrrrr}
\toprule
\rowcolor{tableHeader}
\thlabel{Model} & \thlabel{vs.\ AGG} & \thlabel{Lower} & \thlabel{Spread (pp)} & \thlabel{vs.\ cap} & \thlabel{vs.\ llm-d}\\
\midrule
Qwen  & $-0.90\%$ & 5/6 & 1.86 & $-6.17\%$ & $-18.79\%$\\
Llama & $-1.32\%$ & 4/6 & 1.40 & $-6.66\%$ & --\\
\bottomrule
\end{tabular}
\end{table}

\lead{When finer state matters for service}
On Llama W11 at 0.7, all twelve replays met both TPOT budgets. Yet OSR stayed out of fallback and reached 99.78--99.96\% interactive attainment across six runs, while AGG ranged from 38.49 to 94.79\%. Four AGG runs spent 59--61\% of replay in fallback, with interactive p99 TTFT of 813--828\,ms versus 345--363\,ms for OSR. Figure~\ref{fig:resident-state}(c) shows the first four runs per arm across dates. One of two further same-session blocks reproduced the long fallback episode.

In twelve other high-load pairs, AGG never entered fallback alone. OSR saved 1.30\% on average. Replacing receipt times with reference values changed mean energy by less than 1\% in each of four model--load cohorts.

\lead{Dispatch order} We repeated W02, W10 and W18 at 0.5, replacing $P-C_i$ in Eq.~\eqref{eq:pending} by $(P-p_i)/2$, the expected suffix under a random order. FIFO changed 3.57--5.64\% of otherwise eligible checks with at least two pending requests. Relative to the mean suffix, FIFO used 0.34\% less energy on Qwen and 0.20\% more on Llama. Interactive attainment fell in five of six pairs. The snapshot distinction in Figure~\ref{fig:fifo}(b) gives no consistent replay advantage.

\lead{Alternative dispatchers}
Our PackServe-style control amortizes prefill across recent replies and shares the OSR profile, waiting and fallback. Against it OSR saved 17.87\% on Qwen and 17.51\% on Llama at 0.5. At 0.7, the changes were $-2.17\%$ and $+0.52\%$.

\lead{Fewer active replicas} With the fourth GPU powered but unused, least-loaded routing over three replicas (LL3) used 0.20\% more energy than OSR on Qwen and 1.44\% less on Llama across W03, W11 and W19 at 0.5. Interactive attainment fell 4.62--6.66 points. LL3 missed a TPOT budget in four of six runs. OSR met both throughout.

Immediate gateway adaptations of Llumnix, llm-d and Astrolabe omit waiting and fallback. Against these, OSR saved 18.74--19.16\% on Qwen at 0.5. On Llama W19 at 0.7 they reached 91.73--93.45\% interactive attainment against OSR's 23.90\%, but every policy exceeded the I decoding budget. These cross-date comparisons cover only dispatch.

\subsection{Where the benefit breaks down}
\label{sec:boundary}

\begin{figure}[t]
\centering
\includegraphics[width=\columnwidth]{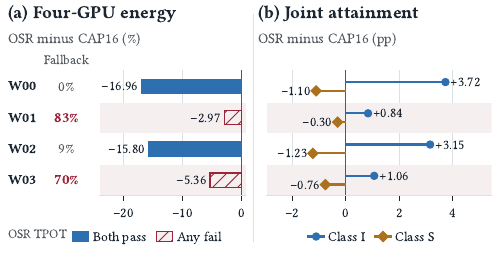}
\caption{Qwen code workload at fixed nominal load 0.5. Each row compares OSR with patient CAP16 on the same arrivals. (a) Relative four-GPU energy change and OSR fallback share. Hatching marks an OSR decoding-budget miss. (b) Joint-attainment changes for I and S.}
\Description{OSR consumes less energy and improves interactive joint attainment in all four windows. Standard-class joint attainment falls in all four. OSR meets both decoding budgets in W00 and W02.}
\label{fig:code-transfer}
\end{figure}

\lead{Code workload at fixed nominal load}
At 0.5 on four Qwen Code windows, OSR saved 10.27\% against CAP16. Joint attainment rose 2.19 points for I but fell 0.85 for S (Figure~\ref{fig:code-transfer}). For S, first-token-only misses rose from 0 to 1.86\%, outweighing the decoding gain (Table~\ref{tab:miss-split}).

OSR missed the I decoding budget on W01 and W03, spending 83\% and 70\% of replay in fallback. W00 and W02 met both budgets but I p99 TTFT reached 575 and 578\,ms. Even without fallback on W00, I p99 wait was 457\,ms under OSR and 18\,ms under CAP16.

Code replays had more arrivals (44,126--46,420 versus 35,549--38,630) and shorter replies (22.7--24.7 versus 95.1--110.1 tokens), which could narrow the chance to join a decode.

\lead{Where the energy saving ends}
A separate four-GPU sweep compared OSR with patient CAP16 on W03, W11 and W19. Qwen's mean energy changes at loads 0.5, 0.6 and 0.7 were $-6.19\%$, $-6.53\%$ and $-0.33\%$. It saved energy on all three windows at 0.5 and 0.6 but only one at 0.7. Llama saved 0.86\% at 0.6. All 24 runs met both TPOT budgets.

\lead{Higher load on conversation traces}
In the primary comparison at load 0.7, OSR used more energy than CAP16 on Qwen W03 ($+4.33$\,Wh), Llama W03 ($+6.31$\,Wh) and Llama W19 ($+4.35$\,Wh) in Figure~\ref{fig:window-energy}. Neither W03 replay entered OSR fallback. Across six pairs per model at 0.7, Qwen saved 1.03\% and Llama used 0.45\% more (Table~\ref{tab:headline}).
In the remaining three Llama windows OSR used 0.12--0.93\% more energy while interactive attainment reached 99.90\%, 70.96\% and 99.80\%, versus 15.87\%, 21.93\% and 14.18\% with CAP16.

On Qwen W03, W11 and W19, immediate and patient OSR averaged 140.0 and 7.0 idle dispatches at 0.5, converging to 9.0 and 8.3 at 0.7. The interaction shrank from $-87.56$ to $-12.19$\,Wh. Only two high-load blocks reversed. Waiting appears to have fewer idle placements to avoid. The counters cannot separate prefill and decode energy.

\lead{First-token budget in fallback}
Llama W07 at 0.7 met both TPOT budgets (2.28\% and 1.16\% miss rates) but spent 28.64\% of replay in fallback, and interactive attainment fell to 70.96\%.

W19 shows how little a decoding bound alone can say about service. All 15,903 interactive requests completed, but only 3,801 (23.90\%) met both targets. Of 12,102 failures, 11,280 missed only TTFT, five missed only TPOT and 817 missed both. Correcting every decoding miss while holding TTFT fixed would raise attainment to just 23.93\%. The ledger recorded 822 misses (5.17\%) and ended at $Q_I=208.55$. The miss rate exceeded 5\% despite satisfying the accounting bound $5\%+208.55/15{,}903\simeq6.31\%$ in Eq.~\eqref{eq:ledger}.

On W19, 12,080 interactive dispatches had less than one tick remaining. The p99 wait consumed 497 of 500\,ms. Immediate idle use in normal mode raised attainment to only 24.01\%. Both arms spent 77.9\% of replay in fallback. Shortening both modes' allowances raised W19 attainment to 90--92\% in cross-date trials but pushed W11 into fallback.

We therefore changed only fallback release (OSRF). OSRF disallows further deferral when another tick would cross $a_i+R_k$. We fixed $R_k$ before testing by subtracting the fitted prefill time for a maximum-length prompt and two ticks from $T_k$, then rounding down to 10\,ms ($R_I=0.30$\,s, $R_S=1.80$\,s). The fallback cap and normal decisions stay unchanged.

OSR ran first in both W19 blocks (Figure~\ref{fig:evaluation-evidence}(d)). Fallback still occupied about 78\% of each replay. Interactive p99 wait fell to 296--297\,ms and p99 TTFT to 652--659\,ms (Table~\ref{tab:w19-release}). Interactive attainment rose from 23.88\% to 85.79\% and from 24.07\% to 85.41\%. Yet 10.6--10.7\% still missed TTFT and OSRF met both TPOT budgets in only one block.

\begin{table}[t]
\centering
\caption{Paired W19 fallback intervention. Wait and TTFT are separate interactive p99 values in milliseconds. Miss rates are TPOT misses over revealed requests in each class. Bold marks the only run within both TPOT budgets.}
\label{tab:w19-release}
\resulttable
\setlength{\tabcolsep}{2.8pt}
\begin{tabular}{clrrrr}
\toprule
\rowcolor{tableHeader}
\thlabel{Block} & \thlabel{Policy} & \thlabel{Wait} & \thlabel{TTFT} & \thlabel{I (\%)} & \thlabel{S (\%)}\\
\midrule
1 & OSR  & 497 & 854 & 5.36 & 2.53\\
  & OSRF & 296 & 652 & \resultink{\textbf{4.89}} & \resultink{\textbf{2.47}}\\
2 & OSR  & 498 & 847 & 5.09 & 2.38\\
  & OSRF & 297 & 659 & 5.40 & 2.54\\
\bottomrule
\end{tabular}
\end{table}

Median interactive TTFT fell by about 202\,ms in both blocks, close to the 200\,ms earlier cutoff. This supports the timing explanation on one window with fixed arm order. On W11 at 0.7 and W03 at 0.5, fallback stayed inactive and attainment changed by at most 0.08 points.

\lead{Repeat windows} In separate four-policy replays of W11 and W19 at 0.7, OSR improved both classes over CAP16 on both models but saved energy in only one of four pairs. On Llama W19 all four policies missed the I decoding budget.

\lead{What simulation misses} Simulation overstated savings in 14 of 15 pairs at 0.5 and all 12 at 0.7 (Figure~\ref{fig:evaluation-evidence}(c)). The mean overestimates were 2.88 and 6.38 percentage points. Six predicted savings became increases. On Llama W19 at 0.7 it predicted no fallback. We measured 77.88\%.

\subsection{What persists after a peak?}
\label{sec:recovery}
We chose two difficult Llama transitions on the direct path. We ran each for 30 minutes at 0.7 and then 30 at 0.5 without draining the queue, clearing balances or restarting replicas. For each policy we also replayed the identical second half from an empty system. A minute passes if both runs meet both TPOT budgets for that minute's arrivals and each class's joint rate is at least its fresh reference minus one percentage point. We date the first match to the third consecutive passing minute, even if the last labels arrive later.

\begin{figure}[t]
\centering
\includegraphics[width=\columnwidth]{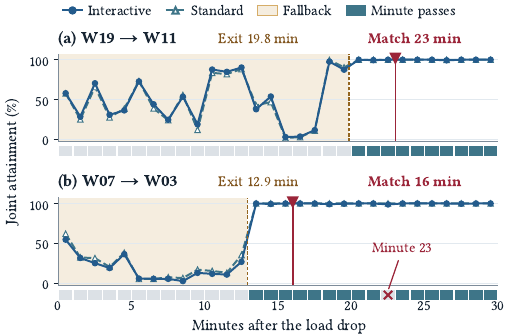}
\caption{Service after the load drops from 0.7 to 0.5 on four replicas. Each point groups OSR requests by arrival minute. Shading ends when both balances fall below five. Dark tiles mark passing minutes. The triangle marks the first three-minute match. The cross marks a later miss.}
\Description{After W19, OSR leaves fallback at 19.8 minutes and matches a fresh W11 at minute 23. After W07 it exits at 12.9 minutes and matches W03 at minute 16, then misses again at minute 23.}
\label{fig:recovery}
\end{figure}

Three minutes after W19 gave way to W11, the waiting queue was empty. Yet 21 requests were in flight, $Q_I$ stood at 169.5 and fallback lasted another 16.8 minutes. OSR exited at 1,189\,s and matched fresh service at minute 23 (Figure~\ref{fig:recovery}). Neither AGG nor CAP12 matched in 30 minutes. Only 1.55\% of interactive arrivals missed TPOT under OSR, yet 65.07\% met both targets versus 99.77\% from a fresh start.

On W07 followed by W03, OSR exited at 775\,s and matched at minute 16. In both sequences the first full minute after exit passed. The match need not persist. In minute 23 on W03, four of 338 interactive requests missed TTFT versus none from a fresh start, breaking the criterion without renewed fallback. Over the two lower-load halves OSR lost 13,814 and 12,827 joint successes relative to fresh starts. AGG and CAP12 lost 14,152--19,878.

\lead{Isolating the balance} With queues empty, we seeded the interactive balance at 208.55 on W11 and 125.90 on W03, both outside the initial condition of Eq.~\eqref{eq:budget}. At a 5\% budget even 4,000 successful reveals remove only 200 units, leaving the first seed above threshold. Fallback lasted 1,168 and 571\,s. The balance alone delayed matching zero-balance controls until minutes 21 and 13.

\subsection{A standalone gateway}
An external client sent Dolly instructions at 18 requests/s using Conversation arrivals. Both models passed an AGG screen at this rate, the highest of three tested. We required non-whitespace text by the TTFT deadline and TPOT within target. Replies stopped naturally or at 512 tokens. Five four-GPU blocks each replayed 32,400 arrivals per policy under OSR, AGG and CAP12.

OSR saved 173\,Wh per 30-minute arrival window over AGG on Qwen (31.56\%, three windows) and 151\,Wh on Llama (22.13\%, two). It used two and three replicas, respectively, against AGG's three or four. All four stayed powered.

\lead{Service tradeoff} On Qwen, 48--95 fewer requests per window met the visible-text and TPOT targets under OSR. On Llama, 1,142 and 3,018 more did. All 15 runs met both TPOT budgets. On Qwen W08, OSR delivered 86,145 joint successes per GPU kWh against 57,059 for AGG, yet 66 fewer successes in total. A higher ratio can hide a service loss.

\lead{Cost and scope} OSR used 0.30--0.75 CPU cores on average per run. Routing p99 was 0.11--0.29\,ms. Output token counts differed from AGG by less than 0.4\% per window, yet the sequences differed on 74\% of Qwen requests and 82\% of Llama requests on average. These comparisons cannot isolate placement at fixed work or assess response quality.

We excluded a sixth block, Llama W15, where CAP12 drew 133 HTTP 503 responses and a 6.49\,s meter gap and AGG and OSR never ran. Recovery through the standalone gateway remains unmeasured.

\section{Related Work}
\label{sec:related}

\begin{table}[!ht]
\centering
\caption{Scheduling decisions and the information they use.}
\label{tab:related}
\resulttable
\setlength{\tabcolsep}{2.0pt}
\begin{tabular}{@{}p{0.289\columnwidth}p{0.31\columnwidth}p{0.36\columnwidth}@{}}
\toprule
\rowcolor{tableHeader}
\thlabel{System} & \thlabel{Decision} & \thlabel{Key input}\\
\midrule
Festina~\cite{festina} & Placement & GPU power\\
$\mu$-Serve~\cite{muserve} & Multiplexing & Latency, throughput\\
Symphony~\cite{symphony} & Deferred dispatch & Batch window\\
SLOs-Serve~\cite{slosserve} & Tokens, rerouting & Stage SLOs\\
LayerKV~\cite{layerkv} & Prefill admission & Progress, length\\
PackServe~\cite{packserve} & Request packing & Reuse, median length\\
Kairos~\cite{kairos} & Decode batch & Tightest slack\\
Reservoir~\cite{reservoir} & Prefill chunk & Cumulative deadline\\
Cascade~\cite{cascade} & Priority, prefetch & Latency budget\\
ServiceDebt~\cite{servicedebt} & Worker choice & Work shape, age\\
Nimbus~\cite{nimbus} & Local or remote & Remote cutoff\\
\rowcolor{tableModerate}
\textbf{OSR} & Place or recheck & Resident spans, FIFO\\
\bottomrule
\end{tabular}
\end{table}

\lead{Whose delay matters?} ServiceDebt~\cite{servicedebt} estimates an arrival's TTFT from prefix reuse and the shape and age of outstanding work. OSR estimates how much delay the arrival would impose on each resident. A busy replica can offer a short first-token delay for the newcomer yet have a stream with almost no slack. Swapping two pending prompts can change admission at identical counts and volume (Figure~\ref{fig:fifo}(b)). PackServe~\cite{packserve} amortizes prefill over the recent median reply length. Our adaptation uses up to 256 replies without cache reuse or engine feedback.

\lead{When to commit} At the remote cutoff, Nimbus~\cite{nimbus} tests whether local prefill and decode can meet latency targets for both new and committed requests before offloading. OSR can leave a powered peer idle and recheck a busy replica at the next routing pass using the latest receipts. We vary admission and waiting independently on the same powered GPUs. Our comparison measures the energy cost of choosing an idle peer after rejection. It does not rank OSR against Nimbus or ServiceDebt.

\lead{Where slack is spent} LayerKV~\cite{layerkv} uses decode progress and predicted remaining length to bound prefill time. Eq.~\eqref{eq:stream} uses the same budget form over two steps. OSR checks pending prompts as well, before dispatch and without predicting reply length. Reservoir sizes prefill chunks by cumulative deadlines~\cite{reservoir}. Kairos batches short sequences by minimum decode slack~\cite{kairos}. Cascade budgets cache retrieval~\cite{cascade}. SLOs-Serve can reroute declined requests~\cite{slosserve}. Symphony defers dispatch to batch requests~\cite{symphony} (Table~\ref{tab:related}).

\lead{Other control points} OSR acts at replica selection~\cite{llmd,astrolabe}. It leaves scheduling~\cite{orca,scorpio,jitserve,andes}, migration~\cite{llumnix} and phase placement~\cite{distserve,splitwise,deepserve} to the serving system. Other controls target parallelism~\cite{atp}, expert locality~\cite{eldr}, capacity~\cite{dynamollm,ecoserve} or power~\cite{throttllem,festina,muserve,polca}.

\section{Conclusion}
The energy cost of protecting ongoing streams depends on what happens after rejection. In all 18 four-arm blocks at loads 0.3 and 0.5, OSR's resident checks cost more than a cap with immediate idle dispatch and less with waiting. Against phase counts at load 0.5, OSR saved energy in 15 of 18 fixed-work pairs but raised interactive p99 TTFT in all 18. The operator must decide how much of the first-token budget users can spare.
\clearpage


\end{document}